\documentclass[11pt]{article}
\usepackage[preprint]{acl}
\usepackage{times}
\usepackage{latexsym}
\usepackage[T1]{fontenc}
\usepackage[utf8]{inputenc}
\usepackage{microtype}
\usepackage{inconsolata}
\usepackage{graphicx}
\usepackage{booktabs}
\usepackage{amsmath,amssymb}
\graphicspath{{figures/}}

\title{AcousticCompass: Matched Representations Reveal Gain Direction in Audio Language Models}
\author{
  Jiaming Li$^{1}$\thanks{Equal contribution.}
  \quad Zilu Zong$^{2}$\footnotemark[1]
  \quad Xin Deng$^{3}$\footnotemark[1] \\
  $^{1}$College of Artificial Intelligence \\
  $^{2}$College of Software \\
  $^{3}$College of Cryptology and Cyber Science \\
  Nankai University, Tianjin, China
}
\begin{document}
\maketitle

\begin{abstract}
Gain direction is defined relative to a source recording, yet acoustic probes often use a single hidden state. We introduce \textbf{AcousticCompass}, which compares matched recordings through independent state differences or order-sensitive paired representations. Across two frozen Audio Language Models and two speech corpora, matched probes achieve 82.79--97.71\% accuracy versus 53.36--64.05\% for single-state probes. The order-sensitive component has a scale-corrected within-class variance ratio of 0.80--1.07\%. Despite high probe accuracy, the models' native A/B loudness judgments remain near chance.
\end{abstract}

\section{Introduction}
Audio Language Models (Audio LLMs) are probed to study acoustic and linguistic information in their hidden states \citep{xu2025qwen25omni,pimentel2020infoprobing}. Such probes often use a single recording, whereas the direction of a gain change depends on its source recording.

We study controlled digital gain across two Audio LLMs and two speech corpora. Matched representations yield higher gain-direction accuracy than single-state probes, including when the two recordings are encoded separately.

\textbf{AcousticCompass} expresses this comparison in two ways: a difference between independently encoded states, or the order-sensitive component of a pair presented in both orders. We evaluate these representations using random projections, dimension-matched PCA, and component reinjection. We also trace layer-wise decodability and compare probe accuracy with the models' native loudness choices. Prior work analyzes residuals between matched speech samples \citep{cassini2025emphasis} and speech minimal pairs \citep{he2025layerwise}. Probe accuracy also need not reflect the model's task behavior \citep{ravichander2021probing,peng2026represented}.

\begin{figure*}[t]
  \centering
  \includegraphics[width=0.90\textwidth]{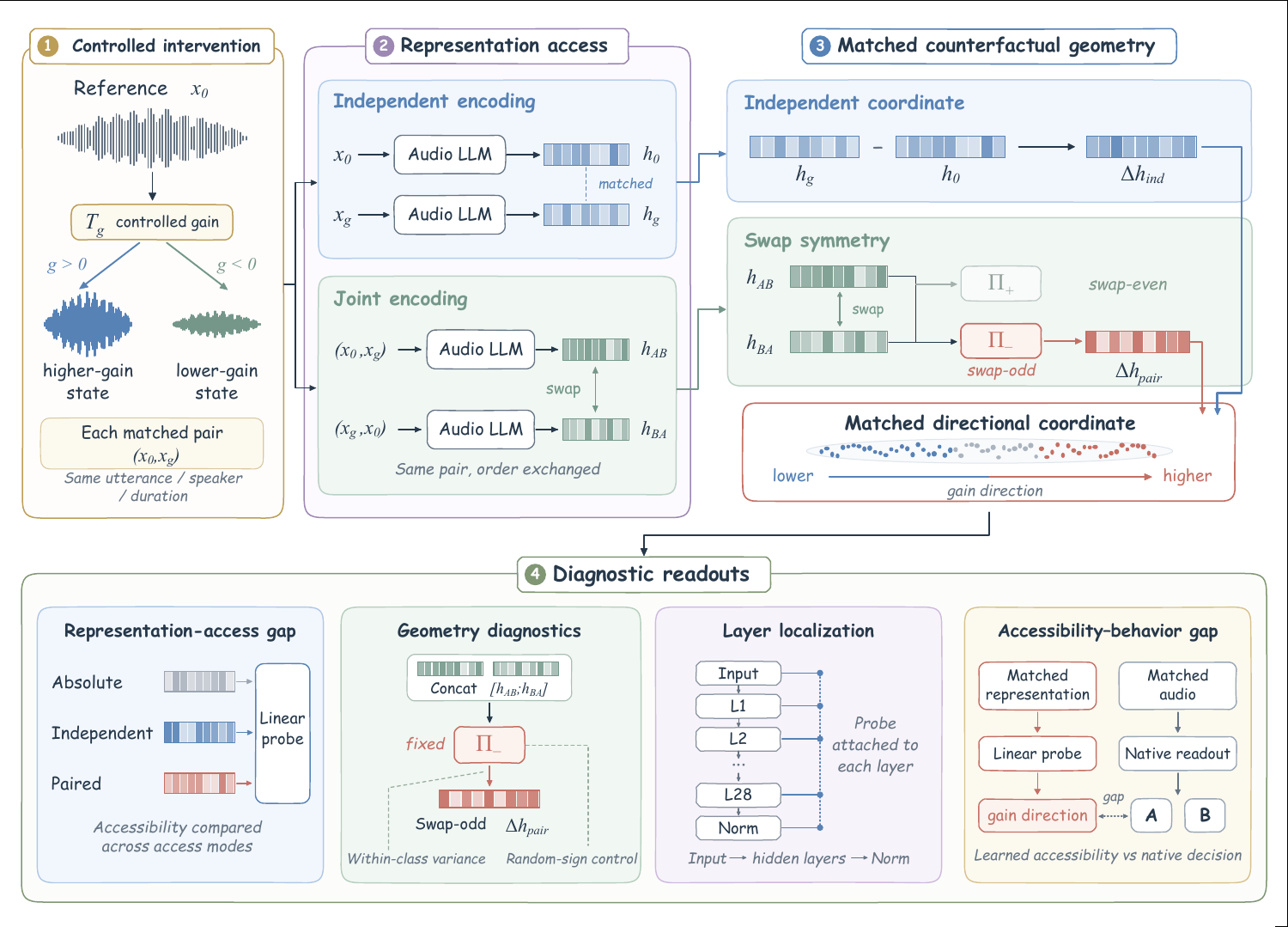}
  \caption{\textbf{AcousticCompass.} A controlled gain intervention forms a matched reference--intervention pair. Independent encoding uses a state difference; joint encoding uses the order-sensitive component under pair reversal. Both are evaluated with frozen Audio LLMs.}
  \label{fig:framework}
\end{figure*}
\section{Related Work}

Probing classifiers are widely used to investigate information accessible from neural representations~\cite{pimentel2020infoprobing,hewitt2019control}. In speech models, layer-wise minimal-pair probing has revealed how linguistic information varies across processing stages~\cite{he2025layerwise}. However, successful decoding does not establish that the underlying model uses the recovered information in its predictions~\cite{ravichander2021probing}. This distinction motivates separating representational accessibility from downstream behavior.

Recent studies have identified a representation–behavior gap in audio-language models, where prosodic and paralinguistic cues may be recoverable from internal representations, yet are insufficiently reflected in model responses~\cite{peng2026represented,pang2026voxparadox}. Complementary work on amnesic probing and contrastive activation addition investigates the behavioral effects of modifying internal representations~\cite{elazar2021amnesic,rimsky2024caa}. Whereas intervention-based methods examine causal utilization, our analysis focuses on the accessibility and geometry of relational acoustic information in frozen Audio LLMs, while separately evaluating their native decisions.

Matched comparisons provide another perspective on acoustic representations. Cassini et al.~\cite{cassini2025emphasis} analyze residuals between matched neutral and emphasized utterances, revealing structured, low-dimensional variation associated with prosodic emphasis. We instead investigate controlled digital gain direction, which is defined relative to a reference recording rather than by an isolated signal. Beyond differences between independently encoded states, we examine order-sensitive components obtained by reversing jointly encoded audio pairs. By analyzing the geometry of these relational representations and comparing probe accessibility with native loudness judgments, we investigate how matched comparison coordinates make relative gain direction more accessible for decoding, even when the models' own decisions remain unreliable.

\section{Methodology}
\paragraph{Controlled pairs.}
For source utterance $i$, we construct a reference recording $x_{i,0}$ and a modified recording $x_{i,g}$ under gain condition $g\in\{-3,+3\}$\,dB and label $y_{i,g}=\operatorname{sign}(g)$. The main experiment uses WORLD-based resynthesis \citep{morise2016world}, with both conditions derived from the same processed source. Each pair shares speaker, content, and duration. A separate direct-waveform control applies $T_g(x)=10^{g/20}x$; we also test $|g|\in\{1,3,5\}$\,dB.

\paragraph{Matched representations.}
A single-recording representation may reflect speaker identity, linguistic content, and source-specific acoustics alongside gain. Subtracting the reference state removes components shared by the two recordings and can reduce variance when their state fluctuations are positively correlated. Other intervention-dependent information may still remain in the difference.

We extract the final-normalized last prompt-token state of a frozen model. Let $\Phi(x)$ denote the single-audio state. The endpoint baseline uses $h_{\mathrm{abs}}=\Phi(x_{i,g})$. Independent matching subtracts the source state:
\begin{equation}
\Delta h_{\mathrm{ind}}=\Phi(x_{i,g})-\Phi(x_{i,0}).
\label{eq:ind}
\end{equation}
For joint encoding, we present $AB=(x_{i,0},x_{i,g})$ and $BA=(x_{i,g},x_{i,0})$, obtaining states $h_{AB}$ and $h_{BA}$. We decompose them as
\begin{equation}
h_+=\frac{h_{AB}+h_{BA}}{2},\qquad
h_-=\frac{h_{AB}-h_{BA}}{2}.
\label{eq:parts}
\end{equation}
The swap operator $\mathcal{S}$ exchanges the two presentation orders, $(h_{AB},h_{BA})\mapsto(h_{BA},h_{AB})$. Therefore $h_+\xrightarrow{\mathcal{S}}h_+$ is the symmetric (order-invariant) component, whereas $h_-\xrightarrow{\mathcal{S}}-h_-$ is the antisymmetric (order-sensitive) component. The antisymmetric component thus captures representation changes associated with reversing the audio order, including any order-dependent information beyond gain direction. The paired representation is $\Delta h_{\mathrm{pair}}=h_-$. Figure~\ref{fig:framework} shows both paths.

\paragraph{Geometry.}
We measure within-class spread by the mean covariance trace $W(H)=\tfrac12\sum_y\operatorname{tr}\!\bigl(\operatorname{Cov}(H\mid y)\bigr)$, and report the scale-corrected ratio
\begin{equation}
R_{\mathrm{var}}=\frac{4W(h_-)}{W(h_{AB})+W(h_{BA})}.
\label{eq:var}
\end{equation}
The factor of four compensates for the $1/2$ in the definition of $h_-$, so that $4W(h_-)=W(h_{AB}-h_{BA})$. We compare $h_-$ with same-dimensional random projections of $[h_{AB};h_{BA}]$ and with 64-dimensional training-fold PCA. To test how reintroducing order-invariant variation affects gain-direction decoding, we use component reinjection:
\begin{equation}
h_\alpha=h_-+\alpha h_+,\quad
\alpha\in\{0,0.25,0.5,1,2\},
\label{eq:reinject}
\end{equation}
where $h_{\alpha=0}=h_-$ and $h_{\alpha=1}=h_{AB}$.

\paragraph{Probe and native evaluation.}
Five outer speaker-disjoint folds keep every variant of a source together. A ridge probe uses training-speaker standardization and four-fold inner speaker validation over 13 penalties from $10^{-6}$ to $10^6$. We report speaker-macro accuracy, conditional speaker-bootstrap intervals obtained by resampling speakers within each model--corpus setting, and speaker-level sign-flip tests with Holm correction.
% EXPERIMENT-RECORD CHECK REQUIRED before camera-ready submission:
% Bootstrap: specify the exact number B of resamples and the conditioning/fixed
% quantities from the code (e.g., which trained models, folds, test predictions,
% prompts, or hyperparameters were fixed). These are not documented in the
% available paper or verified execution records and must not be guessed.
The ridge probe measures how accurately gain direction can be linearly decoded from frozen representations. Native A/B accuracy instead measures the model's choice of the louder recording, without a fitted probe.
% EXPERIMENT-RECORD CHECK REQUIRED: state whether the native A/B choice used
% (i) generated A/B answer text or (ii) the sign of A-versus-B token logits.
% The model's A/B logit decomposition is reported separately in Results; its
% existence alone does not establish which rule generated Table 1 accuracy.
The cohorts contain 84 ESD sources from 10 speakers \citep{zhou2021esd} and 92 LibriSpeech sources from 20 speakers \citep{panayotov2015librispeech}. Models are Qwen2.5-Omni-7B and MiniCPM-o 2.6 \citep{openbmb2025minicpmo}.

\section{Experiments and Results}
\subsection{Matching Reveals Gain Direction}
Table~\ref{tab:matched-controls} consolidates single-state, independently matched, jointly matched, and native-response results. Probes on single modified recordings achieve 53.36--64.05\% accuracy, compared with 84.05--97.62\% for independent differences and 82.79--97.71\% for paired $h_-$. Against concatenation of the same independently encoded states, differencing improves accuracy by 20.81--27.67 percentage points; all four comparisons remain significant after Holm correction.

\begin{table*}[t]
\centering
\footnotesize
\setlength{\tabcolsep}{4pt}
\begin{tabular}{@{}lrrrrrrr@{}}
\toprule
\textbf{Model / corpus} & \textbf{Abs.} & \textbf{Concat} & \textbf{Diff.} & \textbf{Pair $h_-$} & \textbf{$\Delta$ (pp)} & \textbf{Scaled pair} & \textbf{Native} \\
\midrule
Qwen / ESD            & 53.36 & 60.68 & 84.05 & 84.34 & +23.36 & 82.48 & 53.21 \\
Qwen / LibriSpeech    & 55.83 & 59.50 & 87.17 & 82.79 & +27.67 & 77.54 & 49.75 \\
MiniCPM / ESD         & 64.05 & 76.81 & 97.62 & 97.71 & +20.81 & 97.71 & 49.72 \\
MiniCPM / LibriSpeech & 58.71 & 66.83 & 93.75 & 85.75 & +26.92 & 82.00 & 49.25 \\
\bottomrule
\end{tabular}
\caption{\textbf{Gain-direction decoding and native loudness choices (\%).} Abs.: single modified-recording state; Concat: independently encoded reference and intervention states concatenated; Diff.: their difference; Pair $h_-$: order-antisymmetric joint state; Scaled pair: separately standardized $[h_+;h_-]$; Native: frozen model's A/B choice. $\Delta$ is Diff. minus Concat in percentage points, computed before rounding. Probe results use held-out speaker-macro accuracy. All four Concat--Diff. tests remain significant after Holm correction.}
\label{tab:matched-controls}
\end{table*}

\subsection{Geometry of Matched Representations}
\begin{figure*}[t]
  \centering
  \includegraphics[width=0.85\textwidth]{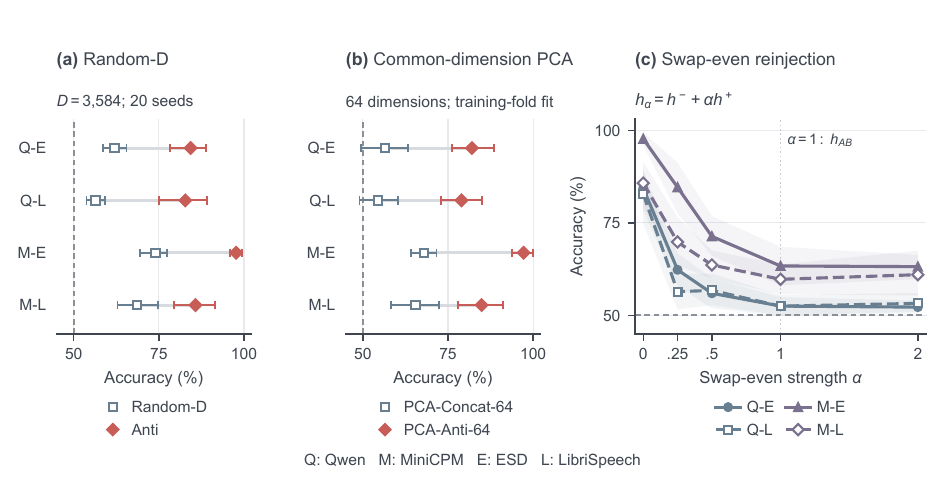}
  \caption{\textbf{Geometry of matched representations.} (a) Same-dimensional random projections; (b) training-fold PCA at 64 dimensions; (c) accuracy when the order-invariant component is added to $h_-$ ($\alpha=1$ restores $h_{AB}$).}
  \label{fig:geometry}
\end{figure*}

In the paired representation, $R_{\mathrm{var}}$ is 1.02\%, 1.07\%, 0.82\%, and 0.80\% across the four settings. Figure~\ref{fig:geometry}(a) compares $h_-$ with 20 fixed, dimension-matched random projections. Its accuracy exceeds their mean by 17.09--26.40 percentage points. At a common 64 dimensions, PCA-$h_-$ reaches 78.96--97.22\% compared with 54.50--67.95\% for PCA on joint-state concatenation (Figure~\ref{fig:geometry}b).

From $\alpha=0$ to $\alpha=2$ in Eq.~\ref{eq:reinject}, accuracy decreases by 24.75--34.54 percentage points (Figure~\ref{fig:geometry}c), while training-set within-class variance increases approximately 746--1005 times. Separately standardizing $h_+$ and $h_-$ before concatenation retains 77.54--97.71\% accuracy (Table~\ref{tab:matched-controls}), showing that component scaling also affects probe accuracy.

\subsection{Robustness and Native Decisions}
Assigning random gain-direction labels at the source level produces mean probe accuracies of 50.00--50.21\%. Direct waveform gain gives 84.49\% (ESD) and 83.21\% (LibriSpeech) with Qwen. Across three fixed Qwen prompts, paired accuracy is 79.71--82.74\% on ESD and 79.96--82.42\% on LibriSpeech; gain signs remain readable at 1, 3, and 5\,dB.

At the sampled last prompt-token position, decoder-input differences are structurally zero. After the first decoder block, gain direction is 98--100\% decodable. Under ``Which recording sounds louder? Answer with A or B only.'', native A/B choice accuracy is 49.25--53.21\% (Table~\ref{tab:matched-controls}). For each presentation order $o$, we also analyze the A/B answer-token logit difference $z_o=\ell_A(o)-\ell_B(o)$. Its order-sensitive and order-invariant terms are $s=(z_{AB}-z_{BA})/2$ and $b=(z_{AB}+z_{BA})/2$, respectively. The magnitude of $b$ exceeds that of $s$ in over 92\% of matched pairs.

\section{Conclusion}
Across two Audio LLMs and two speech corpora, single-state probes recover relative gain direction with limited accuracy, whereas matched representations support substantially higher accuracy. AcousticCompass uses independent state differences and order-sensitive paired representations. Random-projection controls and component reinjection show that the decoding advantage depends on the structure and relative scaling of the matched components. 

\section*{Limitations}
Our study is limited to controlled digital gain interventions, two English speech corpora, and two frozen Audio Language Models. The evaluated utterances and speakers represent a relatively narrow sample, and the findings may not generalize to other languages, acoustic environments, model architectures, or naturally occurring loudness variations. Although we include direct waveform-gain controls, WORLD-based resynthesis may introduce processing-specific cues that are not present in natural speech.

Moreover, AcousticCompass requires matched reference and intervention recordings. Its results therefore characterize the accessibility of relative acoustic information rather than absolute loudness estimation. High linear-probe accuracy does not establish that the underlying model causally uses the decoded information when producing its native responses. Our layer-wise observations are also restricted to the selected prompt-token representation and should not be interpreted as a complete account of acoustic information processing throughout the model.
\section*{Ethical Considerations}
 This study uses speech recordings from the ESD and LibriSpeech corpora and applies controlled signal transformations for model analysis. Speech recordings may contain identifying vocal characteristics, so any redistribution of original or modified recordings must comply with the applicable dataset licenses and usage conditions.
Our analysis concerns aggregate model behavior rather than identifying, profiling, or evaluating individual speakers. Nevertheless, representation-probing methods could potentially expose information about speaker attributes. We therefore caution against interpreting decodable acoustic features as reliable evidence of sensitive personal characteristics or using the reported results for speaker-level decisions.
\section*{AI Assistance Disclosure}
The authors used generative AI tools, including ChatGPT and Claude, to assist with literature searches. The authors take full responsibility for the scientific content, experimental results, statistical analyses, and references presented in this paper.

\bibliography{custom}
\end{document}